\documentclass[11pt]{article}
\usepackage[a4paper,margin=1in]{geometry}
\usepackage{amsmath,amssymb,amsthm}
\usepackage{microtype}
\usepackage{booktabs,tabularx,array,xurl,mathrsfs}
\usepackage{fancyhdr}
\usepackage[hidelinks]{hyperref}
\numberwithin{equation}{section}
\newtheorem{theorem}{Theorem}[section]
\newtheorem{lemma}[theorem]{Lemma}
\newtheorem{proposition}[theorem]{Proposition}
\newtheorem{corollary}[theorem]{Corollary}
\newtheorem{remark}[theorem]{Remark}
\title{Tight Quantum Query Bounds for\\[2pt] Sparse Positive-Definite Linear Systems}
\author{Ziyuan Dong$^{1}$ and Xiang Fan$^{2,*}$\\[0.5ex]
\small $^{1}$Institute of Quantum Computing and Software, School of Computer Science and Engineering,\\
\small Sun Yat-sen University, Guangzhou 510006, China\\
\small $^{2}$School of Mathematics, Sun Yat-sen University, Guangzhou 510275, China\\[0.5ex]
\small E-mail: \href{mailto:dongzy5@mail2.sysu.edu.cn}{dongzy5@mail2.sysu.edu.cn} (Z. Dong)\\
\small \href{mailto:fanx8@mail.sysu.edu.cn}{fanx8@mail.sysu.edu.cn} (X. Fan)\\
\small $^{*}$Corresponding author: Xiang Fan}
\date{}
\hypersetup{bookmarksnumbered=true,bookmarksopen=true,bookmarksopenlevel=1,
pdftitle={Tight Quantum Query Bounds for Sparse Positive-Definite Linear Systems},pdfauthor={Ziyuan Dong and Xiang Fan}}
\newcommand{\eps}{\varepsilon}
\newcommand{\ket}[1]{\lvert #1\rangle}
\newcommand{\bra}[1]{\langle #1\rvert}
\newcommand{\norm}[1]{\left\lVert #1\right\rVert}
\newcommand{\E}{\mathbb E}
\newcommand{\Dtr}{D_{\mathrm{tr}}}

\newcommand{\C}{\mathbb C}
\newcommand{\poly}{\operatorname{poly}}
\DeclareMathOperator{\Tr}{Tr}
\DeclareMathOperator{\diag}{diag}
\begin{document}
\maketitle

\begin{abstract}
We determine the number of matrix queries required to prepare the
normalized state proportional to $A^{-1}b$ for a positive-definite
matrix $A$ in the reversible sparse-access model. Assume
$\kappa^{-1}I\preceq A\preceq I$ and at most $s$ nonzero entries per
row, including the diagonal. The algorithm must signal success with probability at least $1/2$.
Conditioned on success, the output must have trace distance at most
$\eps$ from the target state. For $\kappa\ge2$, $0<\eps<1/10$ and sufficiently large
dimension, the worst-case query complexity is
\[
 \begin{cases}
 \Theta(\kappa), &s=1,2,\\
 \Theta\bigl(\kappa+\sqrt{\kappa}\log(1/\eps)\bigr), &s=3,\\
 \Theta\bigl(\kappa\sqrt{s}\log(1/\eps)\bigr), &s\ge4 .
 \end{cases}
\]
For $s\ge4$ we prove that the joint lower bound for general linear
systems holds for positive-definite matrices, answering a question
of Patel. The matching upper bound follows from the general solver
of Bravo-Prieto, Harrow and Kothari. We construct a weighted Bethe
Hessian whose Schur complement approximates a tridiagonal matrix
uniformly over all inputs. To reach sparsity four, we realize a
scaled nine-sparse matrix as the Schur complement of a four-sparse
positive-definite matrix.

For $s\le2$ we combine inversion of blocks of size at most two with amplitude amplification.
For $s=3$ we give an optimal algorithm. We combine local block
encodings on paths and cycles with nested amplitude amplification
to prepare an approximate solution in $O(\kappa)$ queries. Correcting the residual costs
$O(\sqrt{\kappa}\log\kappa+\sqrt{\kappa}\log(1/\eps))$ queries.
For a prescribed basis vector $b$, the heralded complexity at $s=3$
is $\Theta(\sqrt{\kappa}\log(1/\eps))$.

All three worst-case lower bounds hold for real symmetric matrices
with known support and a fixed, known right-hand side. They remain
valid without a success flag if the output mixture assigns weight
at least $1/2$ to a state within trace distance $\eps$ of the target.
For the precision-dependent bounds, a Fourier measurement on a direct
sum of systems recovers a sequence of hidden labels.
\end{abstract}

\noindent\textbf{Keywords.} Quantum linear systems, positive-definite matrices,
quantum query complexity, sparse matrices, direct product theorems, amplitude amplification.

\smallskip
\noindent\textbf{Mathematics Subject Classification (2020).}
Primary 81P68. Secondary 68Q12, 68Q17, 65F10.

\section{Introduction and main results}\label{sec:intro}

Given oracle access to an invertible matrix $A$ and a circuit preparing
a unit vector $b$, the quantum linear systems problem asks for a state
proportional to $A^{-1}b$~\cite{hhl}. If $\norm A\le1$,
$\norm{A^{-1}}\le\kappa$ and the sparsity is at most $s$, the optimal
matrix query complexity at error $\eps$ is
$\Theta(\kappa\sqrt{s}\log(1/\eps))$ for sufficiently large parameters
in the reversible sparse-access model~\cite{patel,bhk,brsl}.
The real symmetric matrices used in Patel's lower bound are
indefinite. Patel~\cite[Section~10]{patel} asked whether imposing
positive definiteness preserves this joint lower bound.

The scalar approximation problem suggests a possible improvement.
On $[1/\kappa,1]$, a polynomial of degree
$O(\sqrt{\kappa}\log(1/\eps))$ approximates $1/x$ to relative error
$\eps$. The cost of preparing the normalized solution also depends on
the normalization of the polynomial transformation. Indeed, Orsucci and
Dunjko~\cite[Proposition~17]{od} proved an $\Omega(\kappa)$ lower
bound for positive-definite systems of constant sparsity at constant
error in sufficiently large dimension.

We prove that the dependence on $\kappa$ and $\log(1/\eps)$ changes
between three and four nonzero entries per row. With three entries,
the term that depends on precision is
$\sqrt{\kappa}\log(1/\eps)$. A fourth entry suffices to raise it
to $\kappa\log(1/\eps)$. The diagonal counts as one entry since
positive definiteness implies $A_{ii}>0$ for every $i$.

\subsection{Query model and main theorem}

Let $A\in\C^{D\times D}$ be Hermitian with
$\kappa^{-1}I\preceq A\preceq I$, and let each row contain at most
$s$ nonzero entries. A circuit prepares the unit vector $\ket b$. The target is
\[
     \ket{x_A}=\frac{A^{-1}\ket b}{\norm{A^{-1}\ket b}},
     \qquad X_A=\ket{x_A}\bra{x_A}.
\]
We write $\norm{\cdot}$ for the Euclidean or spectral norm and
$\Dtr(\sigma,\tau)=\norm{\sigma-\tau}_1/2$ for trace distance,
where $\norm{\cdot}_1$ is the trace norm. All logarithms are natural
unless the base is indicated. We write $[m]=\{1,\ldots,m\}$, and $\mathbb Z_m$ denotes the integers modulo $m$.

We use the sparse-access convention of Bravo-Prieto, Harrow and
Kothari~\cite{bhk}. A location oracle maps
$\ket{i,\ell}$ to $\ket{i,\nu_i(\ell)}$, where the first $s$ images
of a permutation $\nu_i$ list distinct positions covering the support
of row $i$. A listed value may be zero. A value query maps
$\ket{i,j,z}$ to $\ket{i,j,z\oplus[A_{ij}]}$ for a fixed finite binary
encoding of the entry. The corresponding column oracles are also available.
We count the maximum number of matrix queries over all inputs and
computation branches. Inverse and controlled queries have unit cost.
The circuit preparing $\ket b$, its inverse and arbitrary
oracle-independent unitaries have zero query cost. The encoding is
exact and its bit length is known. We take the worst case over finite
input precisions. The upper bounds are uniform in the precision, and
the lower bounds use only $O(\log(s\kappa/\eps))$ bits per entry.

In the \emph{heralded} problem the algorithm returns a state and a
bit indicating success. The success probability must be at least $1/2$,
and the conditional state must have trace distance at most $\eps$
from $X_A$. Two independent attempts suffice for success probability
at least $2/3$.

We also consider an output state $\tau$ without a flag. We require
only that it admit a convex decomposition
\begin{equation}\label{eq:weak}
    \tau=p\sigma+(1-p)\omega,\qquad 1/2\le p\le1,\qquad
    \Dtr(\sigma,X_A)\le\eps ,
\end{equation}
for density matrices $\sigma,\omega$ that may depend on the input.
The algorithm need not specify the decomposition. Discarding the
flag of a heralded algorithm gives a state satisfying \eqref{eq:weak}.
The unconditional requirement $\Dtr(\tau,X_A)\le\eps$ implies
\eqref{eq:weak} with $p=1$. Conversely, \eqref{eq:weak} allows
$\tau$ itself to have trace distance greater than $\eps$ from $X_A$.

\begin{theorem}\label{thm:classification}
Let $\kappa\ge2$, let $s\ge1$ be an integer and let $0<\eps<1/10$.
For all sufficiently large $D$, the worst-case matrix query
complexity for each of heralded preparation and \eqref{eq:weak} is
\begin{equation}\label{eq:classification}
 \begin{cases}
    \Theta(\kappa) & \text{if } 1\le s\le 2,\\
    \Theta(\kappa+\sqrt{\kappa}\log(1/\eps)) & \text{if } s=3,\\
    \Theta(\kappa\sqrt{s}\log(1/\eps)) & \text{if } s\ge4 .
 \end{cases}
\end{equation}
The implicit constants are absolute. The upper bounds hold whenever
$s\le D$. The lower bounds hold for all $D\ge D_0$, where
$D_0=\poly(\kappa,s,1/\eps)$ suffices. Each lower bound holds for
a family of real symmetric matrices with dyadic entries. Within each
family the support, location permutations and right-hand side are fixed
and known in advance.
\end{theorem}

The lower bounds also apply to pure-state preparation with Euclidean
error at most $\eps$, which implies the same bound on trace distance.
We do not claim matching upper bounds for unconditional trace error.

Patel~\cite{patel} uses a location oracle that writes the column
index into a separate register by XOR. For the families used here
both location conventions can be simulated without queries to the
hidden input. All lower bounds therefore apply in either convention.
The algorithms for $s\le3$ also work in both conventions. For general
$s$ we use the upper bound of Bravo-Prieto, Harrow and
Kothari~\cite[Theorem~4]{bhk}, with the in-place location permutation
and its inverse. The bounds concern matrix queries only.

\subsection{Previous results and proof outline}

Mori, Kikuchi, Benedetti and Rosenkranz~\cite{mori} proved an
$\Omega(\kappa\sqrt{s})$ lower bound at constant error.
Patel~\cite{patel} and Bravo-Prieto, Harrow and Kothari~\cite{bhk}
proved the joint lower bound for general matrices. The latter authors
also gave a matching algorithm. Berry, Rawat, Simon and Low~\cite{brsl}
obtained the same asymptotic bounds. Their lower bound uses real
symmetric indefinite matrices with fixed location oracles.

\paragraph{Lower bounds without a success flag.}
An arbitrary state $\omega$ in \eqref{eq:weak} can change the sign of
a small expectation value. Instead of estimating this sign, we encode
the Fourier characters of a sequence of hidden labels in separate
blocks of one linear system. A measurement in the character basis
recovers all labels simultaneously. The probability of this event can
be exponentially small in the number of labels, but $\omega$ cannot
decrease the contribution of $p\sigma$ to this probability.
Section~\ref{sec:word} gives a direct product bound at the required
success probability. Section~\ref{sec:paths} applies it to a signed
path and gives a separate constant-error bound for every sparsity.

\paragraph{Positive definiteness and sparsity.}
For $s\ge9$ we join adjacent layers of a graph by signed perfect
matchings. At each vertex there are $\Theta(s)$ possible destinations
in an adjacent layer. The mean sign of each matching has magnitude
$\Theta(1/\kappa)$. Section~\ref{sec:transfer} identifies a tridiagonal
approximation to the Schur complement of the weighted Bethe Hessian
on the span of the uniform vectors of the layers. A spectral gap on
the orthogonal complement allows us to bound the approximation error
using finitely many moments on the covering tree. The same graph and
permutations work for every admissible assignment of the hidden data.
Section~\ref{sec:joint} derives the joint lower bound and reduces
the sparsity from nine to four.

\paragraph{Inversion on paths and cycles.}
At sparsity three the graph of off-diagonal entries has maximum
degree two. Section~\ref{sec:threeupper} uses overlapping metric balls
to encode a matrix polynomial with normalization arbitrarily close
to a bound on its spectral norm. We adapt nested amplitude amplification
as studied by Low and Su~\cite{ls} to prepare an approximate solution.
A single residual correction then accounts for the dependence on
$\eps$. Section~\ref{sec:completion} completes the proof and treats
a prescribed basis vector as the right-hand side.

\section{A direct product bound for label recovery}
\label{sec:word}

Consider $n$ independent inputs, each with one of $k$ possible labels.
We call the ordered sequence of labels a word. The reductions below
recover the word with probability exponentially small in $n$.
We need a lower bound that applies whenever this probability exceeds
$k^{-n}$ by a sufficiently large exponential factor. We derive the
bound by the multiplicative adversary method of
\v{S}palek~\cite{spalek} and Lee and Roland~\cite{lr}.

\begin{lemma}\label{lem:word}
Let $\mathcal X$ be a finite set partitioned into $k\ge 2$ nonempty classes
$\mathcal X_h$ of equal size. An input $x$ is accessed by bit queries,
and its label is the index $h$ of its class. Suppose $G$ is a symmetric
stochastic matrix with nonnegative entries on $\mathcal X$ such that
for every $x\in\mathcal X_h$,
\[
 \sum_{y\in\mathcal X_{h'}}G_{xy}
   =\begin{cases}
       0 & h'=h,\\
       1/(k-1) & h'\ne h.
     \end{cases}
\]
For each bit position $j$ let $(\Delta_j)_{xy}=[x_j\ne y_j]$, and
suppose $\norm{G\circ\Delta_j}\le 1/d$ for all $j$, where $\circ$
denotes entrywise multiplication. An algorithm making $T$ queries to
$n$ independent uniform inputs has probability of recovering all $n$
labels at most
\begin{equation}\label{eq:word-bound}
 r_c^n(1+2c/d)^T,\qquad
 r_c=\frac1k+\frac{1-1/k}{1+ck/(k-1)}
 \qquad(c>0).
\end{equation}
The query can select both the input and the bit in superposition.
\end{lemma}

\begin{proof}
Let $\Gamma=I+c(I-G)\succeq I$. Its inverse is entrywise nonnegative
since
\[
 \Gamma^{-1}=\frac1{1+c}\sum_{j\ge0}
             \left(\frac{c}{1+c}\right)^jG^j .
\]
The subspace of vectors constant on each class is invariant under $G$.
On this subspace the all-ones vector has eigenvalue $1$ and its
orthogonal complement has eigenvalue $-1/(k-1)$. For the diagonal
projection $P_h$ onto class $h$, applying $\Gamma^{-1}$ to the indicator
of that class therefore gives the value $r_c$ at each point of the
class. The restriction of $P_h\Gamma^{-1}P_h$ to its class is symmetric
and nonnegative with every row sum equal to $r_c$. Consequently
\[
 \norm{\Gamma^{-1/2}P_h\Gamma^{-1/2}}
   =\norm{P_h\Gamma^{-1}P_h}=r_c,\qquad
 P_h\preceq r_c\Gamma .
\]

Purify the algorithm and retain a register containing a uniform
superposition of all input tuples. The uniform vector on $\mathcal X$
is a $1$-eigenvector of $G$, so the initial expectation of
$\Gamma^{\otimes n}$ on the input register is one. In the
Fourier basis of the answer bit a query acts as the identity or as a
phase $R_j$ with diagonal entries $(-1)^{x_j}$ on the selected input.
Since
\[
 R_j\Gamma R_j-\Gamma=2c(G\circ\Delta_j)
       \preceq (2c/d)\Gamma ,
\]
the expectation grows by at most a factor $1+2c/d$ per query.
The same bound holds for a query in superposition, since the
query is block diagonal in the control registers. Operations on
the workspace alone preserve the expectation.

For a word $w=(w_1,\ldots,w_n)$ let $E_w$ be its output measurement
effect on the workspace. The probability of a correct answer on uniform
inputs is the expectation of
\[
 \sum_w (P_{w_1}\otimes\cdots\otimes P_{w_n})\otimes E_w
 \ \preceq\ r_c^n\Gamma^{\otimes n}\otimes I ,
\]
where $\sum_w E_w\preceq I$ allows additional failure outcomes. This
proves~\eqref{eq:word-bound}.
\end{proof}

\begin{corollary}\label{cor:word}
For $k=2^{30}$ and the alphabet $\mathcal F=\mathbb F_2^{30}$,
recovering the word with probability at least $(2^{-27})^n$ on every
input requires $\Omega(nd)$ queries under the hypotheses of
Lemma~\ref{lem:word}.
\end{corollary}
\begin{proof}
Take $c=k$, so $r_c<2/k=2^{-29}$. The probability bound implies
$2n\log 2\le T\log(1+2k/d)\le 2kT/d$, and $k$ is constant.
\end{proof}

\subsection{Biased signs indexed by characters}

For $h,g\in\mathcal F$ write $h\cdot g$ for their inner product over
$\mathbb F_2$. A single input with unknown label $h$ contains a table
for each frequency $g\in\mathcal F$. Fix $0<a\le1$ with $1/a$ an
integer, set $N=2/a$, and let $m\ge1$ be an integer. Each of the $N$
sites of a table has a sign and an offset
$(\sigma_{g,i},d_{g,i})\in\{\pm1\}\times\mathbb Z_m$. The oracle returns the bit
$[(\sigma_{g,i},d_{g,i})=(\sigma,d)]$ on input $(g,i,\sigma,d)$. The promise is
\begin{equation}\label{eq:word-bias}
  \sum_{i=1}^N \sigma_{g,i}=Na(-1)^{h\cdot g}
        \qquad\text{for every } g\in\mathcal F .
\end{equation}
The full collection determines $h$ uniquely. The number of possibilities
for one table is the same for either bias by sign reversal. All tables
may vary independently subject to~\eqref{eq:word-bias}. For $n$ inputs
we add an index $t$ to the table entries and denote the labels by
$h_1,\ldots,h_n$. For $g=(g_1,\ldots,g_n)$, input $t$ contributes the table indexed
by $g_t$.

\begin{lemma}\label{lem:biased}
For the input in~\eqref{eq:word-bias}, the hypotheses of
Lemma~\ref{lem:word} hold with $d=(1+a)\sqrt m/(2a)$.
Consequently, recovering the word of $n$ labels with probability at
least $(2^{-27})^n$ on every input takes $\Omega(n\sqrt m/a)$ queries.
\end{lemma}
\begin{proof}
First construct a transition from a positive-bias table to a
negative-bias table. Choose $Na$ positive sites uniformly without
replacement, flip their signs, and resample their offsets independently
and uniformly. Leave all other sites unchanged. The reverse transition
uses $Na$ negative sites and has the same probability on every reversed
pair, since both transition degrees are
$\binom{(1+a)N/2}{Na}m^{Na}$. The resulting rectangular transition
matrix $B$ has row and column sums one and norm one.

Write $r=2a/(1+a)$. A specified positive site is selected with
probability $r$ in the forward transition. For the bit testing a
positive mark at a specified offset, the row sums of the disagreement
block are at most $r$. Its column sums are at most $r/m$, since in
reverse the site must be selected and the prescribed offset sampled.
For a negative mark these bounds exchange roles. For the resulting disagreement block $B_j$ we obtain
\[
  \norm{B_j}^2\le
  \left(\max_x\sum_y |(B_j)_{xy}|\right)
  \left(\max_y\sum_x |(B_j)_{xy}|\right)\le r^2/m.
\]

To define $G$, first choose a new label $h'\ne h$ uniformly. For each
$g$ keep its entire table unchanged if the two characters agree at
$g$. Otherwise use $B$ or $B^\top$ as appropriate, independently for
each changed table. This gives a symmetric stochastic matrix with the
claimed transitions among classes. For a fixed bit query the block
between classes $h,h'$ in $G\circ\Delta_j$ is zero if the queried
table is unchanged. Otherwise it is $1/(k-1)$ times a tensor product
of its disagreement block with transitions of norm one. Its norm is at
most $r/((k-1)\sqrt m)$. For any vector split into class components
$v_h$, the norm of output component $h$ is bounded by
\[
 \frac{r}{(k-1)\sqrt m}\sum_{h'\ne h}\norm{v_{h'}} .
\]
The matrix averaging over the other $k-1$ classes has norm one.
Therefore $\norm{G\circ\Delta_j}\le r/\sqrt m$, as claimed.
Corollary~\ref{cor:word} finishes the proof.
\end{proof}

\subsection{Sums of symbols and search with a unique marked position}

\begin{lemma}\label{lem:xorsymbol}
Suppose that a letter $h\in\mathcal F$ is the sum of $H\ge1$ unknown
symbols $z_1,\ldots,z_H\in\mathcal F$, with addition given by bitwise
XOR. Recovering the word of $n$ such letters with probability at least
$(2^{-27})^n$ on every input requires $\Omega(nH)$ queries, even when
a query returns an entire selected symbol.
\end{lemma}
\begin{proof}
First allow queries to individual bits of each $30$-bit symbol.
Choose $j$ uniformly from $[H]$ and add a uniform nonzero element
of $\mathcal F$ to $z_j$. This symmetric transition is uniform among the other labels,
and all classes have size $k^{H-1}$. The disagreement matrix for a bit
has row and column sums at most $1/H$. Apply Corollary~\ref{cor:word}
with $d=H$. An XOR query returning an entire symbol can be implemented
with $30$ bit queries, also for a superposition of coordinates.
\end{proof}

\begin{lemma}\label{lem:octiles}
Let $J$ be divisible by eight. In a bit string indexed by
$\{1,\ldots,J\}\times\mathbb Z_u$ there is one mark $(i,d_0)$.
Identifying which of eight equal consecutive groups contains $i$ with
probability at least $1/8+\delta$ on every input requires
$\Omega_\delta(\sqrt{Ju})$ queries for any fixed $\delta>0$.
\end{lemma}
\begin{proof}
Given a marked position, choose a new position uniformly from
the other seven groups. For any bit, the disagreement matrix is a weighted star with
$7Ju/8$ edges of weight $8/(7Ju)$. Its spectral norm is
$\sqrt{8/(7Ju)}$. Apply Lemma~\ref{lem:word} with $k=8$, $n=1$,
$d=\sqrt{7Ju/8}$ and $c$ large enough that $r_c<1/8+\delta/2$.
\end{proof}

\section{Constant error and the three-sparse lower bound}\label{sec:paths}

\subsection{A marked block}

\begin{proposition}\label{prop:constant}
For all $s\ge1$, $\kappa\ge2$ and $0<\eps<1/10$, the requirement
\eqref{eq:weak} costs $\Omega(\kappa\sqrt{s})$ queries in the worst case,
even when the support and right-hand side are known.
\end{proposition}

\begin{proof}
Let $K,u$ be the largest powers of two at most $\kappa,s$, respectively,
and set $J=\max(8,K^2/16)$. Use the mark $(i,d_0)$ of
Lemma~\ref{lem:octiles}. We construct $J$ blocks of size $u$.
We modify the marked block so that its component along the
uniform vector is amplified by a factor close to $K$, while its
spectrum on the orthogonal complement stays inside $[1/K,1]$.

Write $\ket{+}$ for the uniform unit vector on $\mathbb Z_u$.
We use a fixed real symmetric matrix $W$ with a constant number of
nonzeros per row, $W\ket{+}=\ket{+}$ and norm at most $1/16$ on
$\ket{+}^{\perp}$. For all sufficiently large $u$ take the adjacency
matrix $G$ of a simple $6$-regular graph with second largest eigenvalue
at most $5$, which exists by Friedman's theorem~\cite{bord}. Then
\[
             W=(I/4+G/8)^{21}
\]
has the required properties since its base has spectrum in $[-1/2,7/8]$
off the constant vector and $(7/8)^{21}<1/16$. For the finitely many
smaller $u$ use $W=\ket{+}\bra{+}$. Both choices are dyadic.

Let $R_d\ket j=\ket{d-j\bmod u}$ and put $c=255/256$, $e=c-1/K$.
Use $cI$ for each unmarked block and $cI-eWR_{d_0}W$ for block $i$.
On the constant vector the marked eigenvalue is $1/K$. The orthogonal
complement is invariant, and there the eigenvalues belong to
$[c-e/256,c+e/256]\subseteq[1/K,1-2^{-16}]$.
To fix the support, add $\eta\ket{+}\bra{+}$ to every block,
where $\eta=2^{-160}/K$. This keeps the spectrum in $[1/K,1]$.
For the graph construction each pre-existing nonzero value is an
integer multiple of $1/(2^{134}K)$, so the addition cannot cancel it.
For $W=\ket{+}\bra{+}$ the marked off-diagonal entries become
$(-e+\eta)/u\ne0$. Thus every block has full support.
For an entry in row $x$, column $y$ of block $j$, the only
possible contributions from the marked position are indexed by
$(j,z+w\bmod u)$ with $W_{xz}W_{wy}\ne0$. Indeed,
\[
              (WR_dW)_{xy}=\sum_{z+w=d\bmod u} W_{xz}W_{wy}.
\]
The sparsity of $W$ bounds the number of bit queries by a constant,
including the queries to erase the work registers.

Take the uniform right-hand side over all $Ju$ coordinates. Its
normalized solution has probability
\[
          \frac{r^2}{J-1+r^2},\qquad
          r=\frac{c+\eta}{1/K+\eta},
\]
in the marked block. This exceeds $0.36$ since $r\ge 0.996K$,
using $K\ge2$ for $J=8$ and $J=K^2/16$ otherwise.
Under \eqref{eq:weak}, measuring the block index and reporting its
group gives success probability at least
$(0.36-0.1)/2=0.13>1/8$. Lemma~\ref{lem:octiles} yields the claim.
\end{proof}

\subsection{Fourier measurement on a direct sum}

For the precision-dependent lower bounds in
Theorem~\ref{thm:classification}, set
\begin{equation}\label{eq:precision}
 \rho=1/200,\qquad \eps_0=\rho^4,\qquad
 0<\eps\le\eps_0,\qquad
 n=\left\lfloor\frac{\log(1/\eps)}{4\log 200}\right\rfloor .
\end{equation}
Thus $n\ge1$, $n=\Theta(\log(1/\eps))$ and $\eps\le\rho^{4n}$.
For $\eps>\eps_0$ the logarithm is bounded by an absolute constant
and Proposition~\ref{prop:constant} already gives all the lower bounds.

For $h=(h_1,\ldots,h_n)\in\mathcal F^n$ and
$g=(g_1,\ldots,g_n)\in\mathcal F^n$ write
\[
  \chi_h(g)=(-1)^{\sum_t h_t\cdot g_t},\qquad
  \ket{\phi_h}=k^{-n/2}\sum_{g\in\mathcal F^n}\chi_h(g)\ket g,
  \qquad k=2^{30}.
\]
The Walsh--Hadamard transform maps $\ket{\phi_h}$ to $\ket h$.
For a fixed unit vector $\ket{b_*}$, consider the matrix
$\bigoplus_g A_g$ and right-hand side $\ket{\phi_0}\otimes\ket{b_*}$.
The unnormalized solution is $k^{-n/2}\sum_g\ket g\otimes y_g$,
where $y_g=A_g^{-1}\ket{b_*}$. For any unit vector $\ket p$, the
amplitude of $\ket{\phi_h}\otimes\ket p$ in the normalized solution is
\begin{equation}\label{eq:amplitude}
 \frac{k^{-n}\sum_g\chi_h(g)\langle p|y_g\rangle}
      {(k^{-n}\sum_g\norm{y_g}^2)^{1/2}} .
\end{equation}
The denominator in \eqref{eq:amplitude} normalizes the direct sum.
In particular, the individual norms $\norm{y_g}$ need not be equal.

\begin{lemma}\label{lem:readout}
Let $\Pi_h$ be the measurement effect for reporting the correct word
$h$. Suppose a reference state $X_0$ satisfies
$\Tr(\Pi_h X_0)\ge\rho^{2n}/768$ and $\Dtr(X_0,X_A)\le2\eps$.
For any $\tau$ satisfying \eqref{eq:weak},
$\Tr(\Pi_h\tau)\ge(2^{-27})^n$.
\end{lemma}
\begin{proof}
The triangle inequality gives $\Dtr(\sigma,X_0)\le3\eps$, hence
$\Tr(\Pi_h\sigma)\ge\rho^{2n}/768-3\eps$. Since
$(1-p)\Tr(\Pi_h\omega)\ge0$ and $p\ge1/2$, we obtain
\[
 \Tr(\Pi_h\tau)\ge
 \tfrac12(\rho^{2n}/768-3\eps)
 \ \ge\ \rho^{2n}/2048
 \ \ge\ (\rho^2/2048)^n
 \ >\ (2^{-27})^n ,
\]
using $\eps\le\rho^{4n}$ and $n\ge1$.
\end{proof}

\subsection{A lower bound from signed paths}

\begin{proposition}\label{prop:path}
For $s=3$ and the parameters of Theorem~\ref{thm:classification},
the worst-case cost under \eqref{eq:weak} is
$\Omega(\kappa+\sqrt{\kappa}\log(1/\eps))$.
\end{proposition}
\begin{proof}
Proposition~\ref{prop:constant} gives $\Omega(\kappa)$ queries.
It suffices to prove an $\Omega(\sqrt{\kappa}\log(1/\eps))$ lower
bound in the range \eqref{eq:precision}. First let $\kappa\ge16$ and
let $H$ be the largest power of two at most $\sqrt{\kappa}/2$.
Then $H\ge2$ and $H=\Theta(\sqrt{\kappa})$.
For each $t$ take $H$ hidden symbols $z_{t,1},\ldots,z_{t,H}$
with sum $h_t$ as in Lemma~\ref{lem:xorsymbol}.

In frequency block $g$ use a path with vertices $0,\ldots,(n+1)H-1$.
Its first $nH$ edges, in lexicographic order of $(t,j)$, have signs
$(-1)^{g_t\cdot z_{t,j}}$. The final $H-1$ edges have sign $+1$.
Let $U_g$ be the forward shift with these signs, sending the last
basis vector to zero. Set $\lambda=1-1/H$ and
\[
            A_g=\tfrac14(I-\lambda U_g)^\top(I-\lambda U_g).
\]
This dyadic matrix has a fixed tridiagonal support. Its spectrum lies
in $[(1-\lambda)^2/4,(1+\lambda)^2/4]\subseteq[1/\kappa,1]$,
by the triangle and reverse triangle inequalities.
Each entry needs at most a constant number of symbol queries.

Use $\ket{b_*}=\ket 0$. Since $U_g^\top\ket0=0$,
\[
                  y_g=4\sum_{j=0}^{(n+1)H-1}\lambda^j U_g^j\ket0 .
\]
On the last $H$ vertices the sign is $\chi_h(g)$ and the norm of
$y_g$ is independent of $g$. The probability of finding a vertex in
this final segment is
\[
 \lambda^{2nH}\frac{1-\lambda^{2H}}{1-\lambda^{2(n+1)H}}
 \ \ge\ e^{-4n}(1-e^{-2})\ \ge\ \rho^{2n}/768 ,
\]
since $-2/H\le\log\lambda\le-1/H$.
Conditioned on that segment, the frequency register is exactly
$\ket{\phi_h}$. Lemmas~\ref{lem:readout} and~\ref{lem:xorsymbol}
give the lower bound $\Omega(nH)$.

For $2\le\kappa<16$ use $H=1$ and the signed adjacency $J_g$ on the
path $0,\ldots,n$ with the same rule for the $n$ signs. Set
$A_g=3(I-J_g/8)/4$, whose spectrum is contained in $[9/16,15/16]$.
Conjugating the path by the cumulative edge signs removes all signs.
In the inverse series for $I-J_g/8$ in this basis the monotone walk
to vertex $n$ contributes $8^{-n}$. The bound $\norm{(I-J_g/8)^{-1}}\le4/3$ controls the normalization. Hence the last vertex has probability at least
$(3/4)^2 8^{-2n}$ and again carries $\ket{\phi_h}$. The same argument
gives $\Omega(n)$ queries. The larger of the two lower bounds is at least half their sum,
even though the two families of instances may differ.
\end{proof}

\section{A tridiagonal approximation to the Schur complement}
\label{sec:transfer}

We construct a graph with $n+1$ layers. Each pair of successive layers
is joined by a signed matching. We approximate the Schur complement on
the span of the uniform vectors of the layers by a tridiagonal matrix
whose entries depend only on the mean signs. Replicating each site
allows the layer size to increase while the number of admissible
inputs remains fixed.

Let $n\ge 1$, let $m$ be a power of two, and let $a$ be either $1$ or a
power of two in $(0,1/10]$. Set
\[
 N=2/a,\qquad \theta=\frac{1-a}{5+a},\qquad v=\frac{1}{100},
 \qquad \rho=\frac{v}{2}.
\]
At interface $t\in\{1,\dots,n\}$ the data consist of $N$ pairs
$(\sigma_{t,i},d_{t,i})\in\{-1,1\}\times\mathbb Z_m$ satisfying
\[
 \frac{1}{N}\sum_{i=1}^N\sigma_{t,i}=a b_t,\qquad b_t\in\{-1,1\}.
\]
There is no restriction on the offsets $d_{t,i}$.

\subsection{Signed matchings and the weighted Bethe Hessian}

Choose a power of two $F_0$ and put $B=NmF_0$. The vertices form $n+1$
layers $V_0,\ldots,V_n$ of size $B$. Each layer carries a copy of a
simple $6$-regular graph $G$ on $B$ vertices. For each interface $t$
choose two bijections
\[
 L_t:[N]\times\mathbb Z_m\times[F_0]\longrightarrow V_{t-1},
 \qquad
 R_t:[N]\times\mathbb Z_m\times[F_0]\longrightarrow V_t .
\]
For each $(i,j,f)$ put an edge
\begin{equation}
  L_t(i,j,f)\longleftrightarrow R_t(i,j+d_{t,i},f)
  \quad\text{of weight } v\sigma_{t,i}.
  \label{eq:interface}
\end{equation}
These edges form a perfect matching at each interface. The horizontal
edges of $G$ have weight $\theta$. We retain the horizontal graph also when
$\theta=0$. For symmetric weights $w_{xy}$, use the weighted Bethe Hessian
\cite{bethe}
\begin{equation}
 M_{xx}=1+\sum_{y\sim x}\frac{w_{xy}^2}{1-w_{xy}^2},\qquad
 M_{xy}=-\frac{w_{xy}}{1-w_{xy}^2}\quad (x\sim y),
 \label{eq:bethe}
\end{equation}
with all other entries zero. The diagonal is independent of the data.
For fixed bijections each row has at most $7+2m$ candidate positions,
including the diagonal, the six horizontal positions and all possible
offsets at the incident interfaces.

Let $p_t$ be the unit vector uniform on $V_t$ and zero elsewhere. Set
$P=[p_0,\dots,p_n]$, $Q=I-PP^\top$ and
$C=QMQ|_{\operatorname{ran}Q}$. We extend $C^{-1}$ by zero on
$\operatorname{ran}P$ when it exists. The Schur complement on the
layer-uniform subspace is
\[
 S=P^\top MP-P^\top MQ C^{-1}QMP.
\]
For $e_t$ the degree of $t$ in the path $0,\dots,n$, define a symmetric
tridiagonal matrix $H$ by
\begin{equation}
 H_{tt}=a+e_t\frac{(av)^2}{1-(av)^2},\qquad
 H_{t-1,t}=H_{t,t-1}=-\frac{av b_t}{1-(av)^2}.
 \label{eq:effective-path}
\end{equation}

\begin{lemma}\label{lem:transfer}
There exist $B=NmF_0\le\poly(m,1/a,\rho^{-n})$, a graph $G$ and
bijections $L_t,R_t$, all independent of the data, such that for
every allowed assignment of signs and offsets,
\begin{equation}
 \norm M\le \norm M_\infty\le 2.521,\quad
 C\succeq I/8,\quad \norm{QMP}\le 0.021,\quad
 \norm{S-H}\le\Delta:=\frac{a\rho^n}{32}.
 \label{eq:transfer-bounds}
\end{equation}
Here $\norm{\cdot}_\infty$ denotes the maximum absolute row sum.
\end{lemma}

\subsection{Uniform control of the Schur complement}
\begin{proof}[Proof of Lemma~\ref{lem:transfer}]
We first bound $C$ uniformly. We then determine the limiting moments
of the layered graph and use the gap on $\operatorname{ran}Q$ to control
the number of moments needed for $S$.

\paragraph{The complement of the layer-uniform subspace.}
Require the second largest eigenvalue of the adjacency matrix of $G$
to be at most $5$. With the matching weights set to zero, the eigenvalue
of $M$ corresponding to a horizontal adjacency eigenvalue $\lambda$ is
\[
 1+\frac{6\theta^2-\lambda \theta}{1-\theta^2}
 =a+(6-\lambda)\frac{\theta}{1-\theta^2}.
\]
The layer-uniform subspace has eigenvalue $a$. On its orthogonal
complement the eigenvalues are at least $1/6$, since $\theta\ge 1/6$
when $a\le 1/10$, and the horizontal matrix is the identity when $a=1$.
The absolute row sum is at most $1+6\theta/(1-\theta)\le 5/2$. Restoring the
vertical weights adds a symmetric perturbation with maximum absolute
row sum at most $2v/(1-v)<0.021$.
This proves the first three estimates of \eqref{eq:transfer-bounds}
for every choice of the matchings.

\paragraph{Random bijections and moments.}
Choose the $2n$ bijections independently and uniformly, including the
two maps landing in any one interior layer. Fix an input. Conditional on
$L_t$, the physical matching is uniform because $R_t$ is uniform.
It follows that the matching is independent of $L_t$. Thus, conditional
on the unsigned matchings, the signs on each interface are a uniform
permutation of $B$ signs of mean $ab_t$, independently across interfaces.
This conditional law follows from the random order of the multiset
of signs, even though every site occurs $mF_0$ times.

Set $T=I-M/3$ and $W_j=P^\top T^jP$ for $j\ge 0$. In particular
$W_0=I$ and $\norm T\le\norm T_\infty\le 2$. Consider the covering
tree rooted at a vertex of type $u$, where the type is the layer.
Each vertex of type $t$ has six neighbors of its own type and one
neighbor of each adjacent type, including its parent among these
neighbors. On distinct vertical edges take independent signs of the
corresponding means $ab_t$. Use the same rule \eqref{eq:bethe} on this
tree to define $T$. Let $(w_j)_{ut}$ be the expected sum of the
products of the entries of $T$ over all walks of length $j$ from the
root to vertices of type $t$. Diagonal steps are allowed. Each repeated
traversal of an edge uses the same sign. We have $w_0=I$.

We claim that there are absolute constants $C_0,C_1>1$ such that for
$L\ge 2$ and $B\ge C_0^L$ one can fix $G$ satisfying the eigenvalue
condition and
\begin{equation}
 \max_{u,t}\left|(\E W_j-w_j)_{ut}\right|\le C_1^L/B
 \qquad(1\le j\le L)
 \label{eq:moment-bias}
\end{equation}
for every input. Here the remaining expectation is over the bijections.

To choose $G$, first expose a radius-$L$ ball in the configuration
model for a $6$-regular graph. Including the boundary edges requires
$O(6^{L+2})$ pairings, each with conditional collision probability
$O(6^{L+2}/B)$. At fixed degree, simplicity has probability bounded
away from zero. For a uniformly random simple graph the eigenvalue
condition holds with probability tending to one by Friedman's
theorem \cite[Theorem~1]{bord}, since $2\sqrt{5}<5$.
The expected fraction of vertices whose horizontal radius-$L$ ball
contains a cycle is $O(6^{2L+4}/B)$ in the configuration model.
Choose the constant in Markov's inequality so that the probability
of exceeding this multiple of the expectation is smaller than the
joint probability of simplicity and the spectral bound. We obtain
a graph with both properties and a fraction of such vertices at most
$C_2^L/B$ for an absolute $C_2$.

Start from a uniform vertex in layer $u$ and expose the unsigned
matchings only as needed by walks of length at most $L$. Call the root
and the destination of each newly exposed matching edge centers.
There are at most $O(8^{L+2})$ centers. Declare an exploration defective
if a center has a cyclic horizontal radius-$L$ ball or is within
horizontal distance $2L+1$ of an earlier center in the same layer.
The destination of an unexposed matching edge is uniform among the
unused vertices on the corresponding side of that matching. The
conditional probability of a defect at each new center is thus at most
\[
 O\left(\frac{C_2^L+8^{L+2}6^{2L+2}}{B}\right).
\]
The same bound applies to the initial root. In the absence of a defect,
the relevant horizontal balls in each layer are disjoint trees with
no edge joining two such balls. Each newly exposed matching edge
attaches a fresh tree to the explored part. Traversals of an already
exposed edge are consistent with this tree structure.

Conditional on the unsigned exploration, the exposed signs are sampled
without replacement at each interface. Coupling to independent draws
with replacement fails with probability $O(8^{2L+4}/B)$, by a union
bound on repeated population indices. Every rooted walk sum considered
here has absolute value at most $2^L$. Its average over the root in
layer $u$ is $(W_j)_{ut}$, since the two layer vectors supply the
factor $1/B$. The defect and coupling estimates prove
\eqref{eq:moment-bias} after increasing the absolute constants.

\paragraph{Evaluation of the tree moments.}
We next prove the absolutely convergent identity
\begin{equation}
                  \sum_{j\ge 0}w_j=3H^{-1}.
 \label{eq:tree-moments}
\end{equation}
Conjugation by the sign $\prod_{i=1}^t b_i$ on layer $t$ reduces the
claim to $b_t=1$ for all $t$. Let $T_+$ denote the tree matrix with all
vertical signs set to $+1$. Its entries are nonnegative, since the
diagonal of $M$ is less than $3$. For a vertex $y$, let $g_y(x)$ be
the product of the unsigned weights $\theta,v$ on the unique simple path
from $x$ to $y$, with $g_y(y)=1$. Direct substitution gives
\[
                   (I-T_+)g_y=\tfrac13\mathbf e_y .
\]
Indeed, the term for each neighbor farther from $y$ cancels that
edge's diagonal correction. For $x\ne y$, the neighbor $z$ toward $y$
satisfies $g_y(x)=w_{xz}g_y(z)$ with the unsigned weight, which cancels
the remaining terms. This also holds for zero horizontal weights.

To bound the remainder when iterating this equation, put
$d_y(x)=2^{-\operatorname{dist}(x,y)}$. Then $0\le g_y\le d_y$.
At most one neighbor is closer to $y$. Even allowing one closer
neighbor separately for each edge type, the sum of the absolute
off-diagonal contributions of $M$ at $x$, weighted by
$d_y(z)/d_y(x)$ for neighbors $z$, is bounded by
\[
 \left(2+\frac52\right)\frac5{24}
   +\left(2+\frac12\right)\frac{v}{1-v^2}<0.97 .
\]
Since $M_{xx}\ge 1$, we have $T_+d_y\le 0.99 d_y$.
Consequently $0\le T_+^{j}g_y\le 0.99^j d_y$, and iteration yields
$\sum_{j\ge0}(T_+^j)_{xy}=3g_y(x)$ pointwise.

In a walk from $x$ to $y$ the edges traversed an odd number of times
are exactly those on their simple path. If this path has $k$ vertical
edges, the expected sign of the walk is $a^k$. After taking the sign expectation for each finite walk, all terms
are nonnegative in this choice of basis. Tonelli's theorem therefore
allows us to sum over lengths for each endpoint before summing over
endpoints. The pointwise identity for $T_+$ gives three times the
sum of simple path weights to the target type with vertical weight
$av$. No summability assumption on the unsigned walks over all
endpoints is needed.

To evaluate this last sum, project the simple paths from a fixed root
of the covering tree to nonbacktracking walks from its image in the
finite graph. Each such walk lifts uniquely. The total weight of a
horizontal run, including the empty run, is at most
\[
                  1+\frac{6\theta}{1-5\theta}=\frac1a .
\]
Walks with $k$ vertical steps therefore have total weight at most
$(2av)^k/a^{k+1}$, summable since $2v<1$. For a vector $g$ on the
finite graph, let $Z_x$ be the sum of the weights of these walks from
$x$, each multiplied by the value of $g$ at its endpoint. Let $Y_{xy}$
be the contribution starting with the edge $xy$. With the substituted
weights $w$ we have
\[
 Z_x=g_x+\sum_{y\sim x}Y_{xy},\qquad
 Y_{xy}=w_{xy}(Z_y-Y_{yx}),\qquad
 (1-w_{xy}^2)Y_{xy}=w_{xy}Z_y-w_{xy}^2Z_x .
\]
Substitution into \eqref{eq:bethe} gives $M(w)Z=g$ for every $g$.
This proves invertibility. The layer-constant subspace is invariant
under $M(w)$ and its restriction is $H$ with all $b_t=1$, including
the diagonal corrections computed at $av$. Taking $g$ to be a layer
indicator proves \eqref{eq:tree-moments}. The finite number of layer
types ensures absolute convergence in matrix norm, which is preserved
on undoing the sign conjugation.

\paragraph{First returns to the layer-uniform subspace.}
Define $F_1=W_1$ and, for $j\ge2$, put
\[
 F_j=P^\top TQ(QTQ)^{j-2}QTP,\qquad \vartheta=23/24.
\]
Inserting $PP^\top+Q=I$ between successive factors of $T$ and grouping
by the first return to the layer-uniform subspace gives
\[
 W_j=\sum_{i=1}^j F_i W_{j-i}\qquad(j\ge1).
\]
On $\operatorname{ran}Q$, $QTQ=I_Q-C/3$ has norm at most $\vartheta$
by the bounds on $C$ and $M$. Thus
\begin{equation}
 \norm{F_1}\le2,\qquad \norm{F_j}\le4\vartheta^{j-2}\quad(j\ge2),
 \qquad I-\sum_{j\ge1}F_j=S/3 .
 \label{eq:return-bounds}
\end{equation}
The last identity follows by summing the geometric series on
$\operatorname{ran}Q$. This argument does not require invertibility
of the full matrix $M$.

\paragraph{Concentration and the limiting recurrence.}
Interchanging two images of one bijection changes at most two old
and two new matching edges. The sum of the absolute changes of all
entries of $T$ is at most $8$. For both the original and modified
matrices, $\norm{T^k p_t}_\infty\le2^k/\sqrt B$. Telescoping the
difference of the two $j$th powers consequently bounds the change in
each entry of $W_j$ by $8j2^{j-1}/B$. Reveal the images of the
bijections one at a time. Any two choices of the next image admit a
coupling of completions differing by one interchange, so the same
bound applies to the increments of the exposure martingale.
Azuma's inequality with at most $2nB$ increments gives
\begin{equation}
 \Pr\left\{\left|(W_j-\E W_j)_{ut}\right|>x\right\}
 \le 2\exp\left(-\frac{x^2B}{256n j^2 4^j}\right).
 \label{eq:moment-concentration}
\end{equation}

For fixed parameters and input, take a sequence of allowable $B$
tending to infinity, with $L$ increasing slowly enough that
$C_1^L/B\to0$ and $B\ge C_0^L$. Equations \eqref{eq:moment-bias}
and \eqref{eq:moment-concentration} give $W_j\to w_j$ in probability
for each fixed $j$. The first-return recurrence expresses $F_j$ as
a polynomial in $W_1,\dots,W_j$, since $W_0=I$. Its deterministic
limit $f_j$ satisfies the same norm bounds as in
\eqref{eq:return-bounds} and $w_j=\sum_{i=1}^j f_i w_{j-i}$.
The norm bounds on $f_j$ and \eqref{eq:tree-moments} imply absolute
summability of both coefficient sequences. Summing the recurrence gives
\[
 \left(I-\sum_{j\ge1} f_j\right)3H^{-1}=I,\qquad
 I-\sum_{j\ge1}f_j=H/3 .
\]

\paragraph{A uniform bound for finite layers.}
Write $W,w,F,f$ for the formal power series with the corresponding
matrix coefficients, starting at degree zero for $W,w$ and degree one for $F,f$.
The return recurrences imply $W=(I-F)^{-1}$ and $w=(I-f)^{-1}$.
In particular,
\[
                F-f=(I-F)(W-w)(I-f).
\]
For each of the factors $I-F$ and $I-f$, the sum of the coefficient norms is at most
$1+2+4/(1-\vartheta)=99$. Comparing coefficients through degree $L$
and bounding both remaining tails by \eqref{eq:return-bounds} gives
\begin{equation}
 \norm{S-H}\le
 3\cdot99^2 L\max_{1\le j\le L}\norm{W_j-w_j}
       +576\vartheta^{L-1}.
 \label{eq:finite-transfer}
\end{equation}
Take $L\ge2$ minimal with $576\vartheta^{L-1}\le\Delta/2$ and set
\[
 \delta=\frac{\Delta}{6\cdot99^2L(n+1)},\qquad
 K=L(n+1)^2(2m)^{Nn}.
\]
Choose $B=NmF_0$ with $F_0$ a power of two so that
\[
 B\ge\max\left\{
 C_0^L,\ \frac{2C_1^L}{\delta},\
 \frac{1024 nL^2 4^L}{\delta^2}\log(4K)\right\}.
\]
There are at most $(2m)^{Nn}$ possible inputs, independently of $F_0$.
By \eqref{eq:moment-bias}, \eqref{eq:moment-concentration} with
$x=\delta/2$, and a union bound over the $K$ tests, with probability
at least $1/2$ every entry of $W_j-w_j$ has magnitude at most $\delta$
for every $j\le L$ and every allowed input. Fix one such choice of
bijections. The norm of each difference is at most $(n+1)\delta$,
so \eqref{eq:finite-transfer} gives the desired bound.
The least such $B$ is polynomial in $m,1/a,\rho^{-n}$ because
$N=2/a$, $L=O(\log(1/\Delta))$ and the input count occurs only
inside the logarithm.
\end{proof}

\section{The joint lower bound for sparsity at least four}\label{sec:joint}

\subsection{An endpoint entry of the inverse}

With the notation of Section~\ref{sec:transfer}, put
$\chi=\prod_{t=1}^n b_t$. We bound the projection of $M^{-1}p_0$
onto the uniform vector of the final layer.

\begin{lemma}\label{lem:signal}
For the fixed graph and bijections of Lemma~\ref{lem:transfer},
$M$ is positive definite and
\[
    \norm{M^{-1}}\le 4/a,\qquad
    \chi\,p_n^\top M^{-1}p_0\ge \rho^n/(4a).
\]
\end{lemma}
\begin{proof}
The diagonal entries of $H$ belong to $[a,2a]$ and its absolute
off-diagonal row sums are at most $2av/(1-v^2)$.
Thus $H\succeq0.97aI$. Conjugate $H$ by
$\diag(1,b_1,b_1b_2,\ldots,\chi)$ to get $D_0-J_0$, with $D_0$
diagonal and $J_0$ entrywise nonnegative. The Neumann series
$\sum_{\ell\ge0}(D_0^{-1}J_0)^\ell D_0^{-1}$ converges by strict
diagonal dominance. In its $(n,0)$ entry the contribution of the
monotone path alone gives
\[
      \chi(H^{-1})_{n0}\ge\frac{1}{2a}
                       \left(\frac{av}{2a}\right)^n
                       =\frac{\rho^n}{2a}.
\]
By \eqref{eq:transfer-bounds} we have $S\succeq aI/2$ and
\[
     \norm{S^{-1}-H^{-1}}\le
       \frac{2\Delta}{0.97a^2}<\frac{\rho^n}{4a}.
\]
As $C\succ0$ and $S\succ0$, the full matrix is positive definite.
With $V=P-QC^{-1}QMP$, block elimination yields
\[
 M^{-1}=QC^{-1}Q+VS^{-1}V^\top,\qquad P^\top M^{-1}P=S^{-1}.
\]
This proves the endpoint estimate. For $a\le1/10$ the norm is at most
$8+2(1+8\cdot0.021)^2/a<4/a$. If $a=1$, the horizontal weights
vanish and $\norm{M-I}<0.021$, which also gives the asserted bound.
\end{proof}

\begin{remark}\label{rem:sign}
For $n=2$ the cofactor formula reads
\[
        (S^{-1})_{20}=\frac{S_{01}S_{12}-S_{02}S_{11}}{\det S}.
\]
Although $H_{02}=0$, the Schur complement need not satisfy
$S_{02}=0$. For arbitrarily large layer sizes there are matchings
and signs for which $M\succ0$ and $\chi(S^{-1})_{20}<0$.
\end{remark}

\begin{proof}[Verification of Remark~\ref{rem:sign}]
Take $a=1/16$, $m=1$ and $b_1=b_2=-1$.
Keep the horizontal graph with second adjacency eigenvalue at most
$5$, but replace the bijections of Lemma~\ref{lem:transfer} by ones
matching equal vertex indices across each interface. On the middle
layer assign sign vectors $x,y$
for the two matchings. On $aB$ sites both signs are negative. On the
other sites choose opposite signs, with both orientations equally
frequent. Each sign has mean $-a$. These assignments are realizable
in \eqref{eq:interface}, since $N=32$ and each sign vector has
$17B/32$ negative entries. Permute the sites on the two sides of
each interface in the same order.

Let $T_0$ denote the single horizontal block with vertical weights
set to zero, $\mu=v^2/(1-v^2)$, $\nu=v/(1-v^2)$, $E=T_0+\mu I$,
$D_x=\diag(x)$ and $D_y=\diag(y)$. Eliminating the two end layers gives
\[
 K=T_0+2\mu I-\nu^2(D_xE^{-1}D_x+D_yE^{-1}D_y),\qquad
 p_2^\top M^{-1}p_0=\frac{\nu^2 x^\top K^{-1}y}{B(a+\mu)^2}.
\]
Indeed $E$ has eigenvalue $a+\mu$ on the constant vector. Since
$T_0\succeq aI$ and $\norm{T_0}\le5/2$, we have
$T_0-0.0033I\preceq K\preceq2.501I$. Both $E$ and $K$ are
positive definite, hence so is $M$.
Put $r=(x+y)/2$ and $q=(x-y)/2$. The mean of $r$ is $-a$,
$\norm r^2/B=a$ and $\norm q^2/B=1-a$. The horizontal eigenvalue
bound on the complement of the constant vector yields
\[
 \frac{r^\top K^{-1}r}{B}
 \le \frac{a^2}{a-0.0033}
   +\frac{a-a^2}{a+\theta/(1-\theta^2)-0.0033}<0.31,
 \qquad
 \frac{q^\top K^{-1}q}{B}\ge\frac{1-a}{2.501}>0.37 .
\]
Their difference equals $x^\top K^{-1}y/B$, so $(S^{-1})_{20}<0$
although $b_1b_2=1$.

In this example the adjacent entries $S_{01}$ and $S_{12}$ remain
positive. Let $C_0$ denote the restriction to $\operatorname{ran}Q$
with the vertical weights set to zero. The bounds in
Section~\ref{sec:transfer} give
\[
 \norm{C^{-1}-C_0^{-1}}
 \le \norm{C^{-1}}\,\norm{C-C_0}\,\norm{C_0^{-1}}
 \le 8\cdot0.021\cdot6.
\]
The vector $QMp_i$ is supported on the layers adjacent to $i$.
For consecutive $i,i+1$ these supports are disjoint, and
$C_0^{-1}$ preserves each layer. Since $p_i^\top Mp_{i+1}=a\nu$,
the Schur complement formula gives
\[
 |S_{i,i+1}-a\nu|\le 48(0.021)^3<a\nu\qquad(i=0,1).
\]
Consequently $S_{02}S_{11}>S_{01}S_{12}>0$ by the cofactor formula.
In particular $S_{02}>0$. This choice of bijections violates the
bound on $\norm{S-H}$ in Lemma~\ref{lem:transfer}, since otherwise
Lemma~\ref{lem:signal} would give a positive endpoint entry.
\end{proof}

\subsection{Dyadic rounding and simulation of the sparse oracles}

Let $A_0$ be a real symmetric positive-definite matrix.
Fix a symmetric set of candidate positions that contains its support
and has at most $s$ entries per row. Round the candidate values to the
nearest multiple of the largest power of two
$\tau_0\le\eps/(1000s\kappa)$, using the same rule in both orientations.
Set any candidate rounded to zero equal to $\tau_0$. All other positions
outside the candidate lists remain zero. This gives a matrix $A$ with
\begin{equation}\label{eq:rounding}
     \norm{A-A_0}\le 2s\tau_0\le\eps/(500\kappa).
\end{equation}
If $A$ still has smallest eigenvalue at least $1/\kappa$, then
\[
 \frac{\norm{A^{-1}\ket b-A_0^{-1}\ket b}}
      {\norm{A_0^{-1}\ket b}}
 \le\kappa\norm{A-A_0}.
\]
Indeed the difference is $A^{-1}(A_0-A)A_0^{-1}\ket b$.
Normalization increases this bound by at most a factor of two.
The pure-state trace distance is therefore less than $\eps$.
The final values use $O(\log(s\kappa/\eps))$ bits in our applications.
The candidate positions are fixed. Each row list can be extended
to a permutation, adding zero positions to the first $s$ slots as
needed. Rounding fixes the actual support as well.

\begin{proposition}\label{prop:many}
For $s\ge9$, $\kappa\ge2$ and $0<\eps\le\eps_0$, solving a
positive-definite system under \eqref{eq:weak} requires
$\Omega(\kappa\sqrt{s}\log(1/\eps))$ queries in the worst case.
\end{proposition}

\begin{proof}
Use $n$ from \eqref{eq:precision} and take
\[
 m=2^{\lfloor\log_2((s-7)/2)\rfloor},\qquad
 a=\begin{cases}
       1 &\kappa<320,\\
       2^{\lceil\log_2(16/\kappa)\rceil}&\kappa\ge320 .
    \end{cases}
\]
We have $m=\Theta(s)$, $1/a=\Theta(\kappa)$, and in the second
case $16/\kappa\le a\le32/\kappa\le1/10$.
Take the $n$ inputs of Lemma~\ref{lem:biased}. For each
$g\in\mathcal F^n$, construct $M_g$ by using at interface $t$ the table at
frequency $g_t$ of input $t$. In the notation of
Section~\ref{sec:transfer}, $b_t=(-1)^{h_t\cdot g_t}$, and therefore
$\chi=\chi_h(g)$. Use the same graph and the same bijections for all
$g$. Their simultaneous validity follows from Lemma~\ref{lem:transfer}.

Take $A_0=\bigoplus_g c_*M_g$ with $c_*=1/3$ if $a<1$ and $c_*=2/3$
if $a=1$. For $a<1$ its spectrum is contained in
$[a/12,0.85]\subseteq[4/(3\kappa),0.85]$ by
Lemmas~\ref{lem:transfer} and~\ref{lem:signal}.
In the second case the spectrum is contained in $[0.65,0.69]$.
In both cases \eqref{eq:rounding} and Weyl's inequality give
$\kappa^{-1}I\preceq A\preceq I$ after rounding.
In each row at most $7+2m\le s$ positions are needed.

For the right-hand side $\ket{\phi_0}\otimes p_0$, use
\eqref{eq:amplitude} with $\ket p=p_n$. For every $g$, Lemma~\ref{lem:signal} gives
$\chi_h(g)\langle p_n|y_g\rangle\ge\rho^n/(4ac_*)$ and
$\norm{y_g}\le4/(ac_*)$. The amplitude in \eqref{eq:amplitude}
is therefore at least $\rho^n/16$. Measuring the frequency register
in the character basis on the solution for $A_0$ recovers $h$ with
probability at least $\rho^{2n}/256$. Rounding and Lemma~\ref{lem:readout} preserve the
success probability needed for Lemma~\ref{lem:biased}.

To simulate a query across interface $t$, write the two vertices as
$L_t(i,j,f)$ and $R_t(i',j',f')$ using the known inverse bijections.
There is no matching edge if $(i,f)\ne(i',f')$. Otherwise the
queried offset is $j'-j\bmod m$. Testing the two possible signs at
that offset in table $g_t$ determines the entry, including the case
where both bits vanish. All entries outside the matchings are fixed.
Reversible evaluation of the rounded value and erasure of the work
registers thus require $O(1)$ bit queries, also for a superposition
of blocks, rows and columns. Lemma~\ref{lem:biased} yields
$\Omega(n\sqrt m/a)=\Omega(\kappa\sqrt{s}\log(1/\eps))$ matrix queries.
\end{proof}

\subsection{Reducing the sparsity to four}

We use an orthogonal circuit of constant depth to encode a
nine-sparse matrix in a four-sparse system. The reduction preserves a constant
fraction of the probability of any event measured on the original
solution, even if the event itself has very small probability.

\begin{lemma}\label{lem:four}
Let $A'$ be a real symmetric $d$-dimensional matrix with known
support, at most nine nonzeros per row and
$(\kappa')^{-1}I\preceq A'\preceq I$. There is an absolute constant
$C_*>1$ and a real symmetric matrix $B$ of dimension $O(d)$ with
at most four candidate positions per row such that
\[
      \frac{2}{C_*\kappa'}I\preceq B\preceq\frac78 I .
\]
Its candidate positions are fixed and known. Each value is a known function
of at most one entry of $A'$. With right-hand side $(b',0)$, the
normalized solution has probability at least $1/3$ in the first
$d$ coordinates and, conditioned on that projection, equals the
normalized solution for $A'$ and $b'$.
\end{lemma}

\begin{proof}
Give each vertex $16$ slots and a flag bit. Let $J$ embed the vertex
space at slot zero and flag zero. Four Hadamard layers prepare the
uniform superposition of slots. Assign one slot to each nonzero entry
of the row in a fixed order. At the slot for $A'_{ij}$ act on the flag
by the orthogonal matrix
\[
       \begin{pmatrix}
       -x&\sqrt{1-x^2}\\
       \sqrt{1-x^2}&x
       \end{pmatrix},\qquad x=A'_{ij}.
\]
Set $x=0$ at unused slots. Reverse all occupied directed slots by the
permutation $(i,j)\leftrightarrow(j,i)$, leaving unused slots fixed.
Undo the Hadamards. For the product $U$, the overlap at flag and
slot zero gives $J^\top UJ=-A'/16$ by symmetry. Every occupied slot
contributes the factor $1/16$ and the unused slots contribute zero.
Insert identity layers between consecutive layers having two candidate
entries per row or column, and at both ends. Write
$U=U_{\ell-1}\cdots U_1$ for this sequence of constant length.

Let $C$ have diagonal blocks $3I$, lower adjacent blocks $-U_i$ and
their transposes above the diagonal. Conjugating by the block diagonal
matrix with blocks $I,U_1,U_2U_1,\ldots,U$ reduces $C$ to
$T_\ell\otimes I$, where $T_\ell$ has diagonal $3$ and adjacent
entries $-1$. Thus $I\preceq C\preceq5I$. With $g=T_\ell^{-1}$,
the $(\ell,1)$ block of $C^{-1}$ is $g_{\ell1}U$ and $g_{\ell1}>0$
by the path expansion. Define
\[
 E x=(Jx,0,\ldots,0,Jx),\qquad
 \beta=g_{\ell1}/8,\qquad
 B=\frac18
 \begin{pmatrix}
   (g_{11}+g_{\ell\ell})I&-E^\top\\
   -E&C
 \end{pmatrix}.
\]
The Schur complement of $C$ in $8B$ is
$-g_{\ell1}J^\top(U+U^\top)J=\beta A'$. In particular $B\succ0$.
Every internal row has a diagonal and at most $2+1$ adjacent entries
because of the inserted identities. The two end blocks and the first
$d$ rows also obey the four-entry bound.

We have $\norm{E}=\sqrt2$, so $\norm{8B}\le5+\sqrt2<7$.
The block inverse formula gives
\[
 \norm{(8B)^{-1}}\le 1+
           (1+\norm{C^{-1}E}^2)\kappa'/\beta
          \le1+3\kappa'/\beta .
\]
The stated bounds hold with $C_*=16(1+3/\beta)$.
The unnormalized solution is proportional to $(x,C^{-1}Ex)$ for
$x=(A')^{-1}b'$, so at least one third of its squared norm is in the
first block.
\end{proof}

\begin{proposition}\label{prop:four}
The lower bound of Proposition~\ref{prop:many} also holds for
$4\le s\le8$.
\end{proposition}
\begin{proof}
If $\kappa<2C_*$, Proposition~\ref{prop:path} suffices since both
$\kappa$ and $s$ are bounded by absolute constants. Otherwise use
$\kappa'=\kappa/C_*$ and the \emph{rounded} nine-sparse instance of
Proposition~\ref{prop:many} at $\kappa'$ and precision parameter $\eps$
as $A'$ in Lemma~\ref{lem:four}. We first project onto the initial block and then measure the
frequency register in the character basis. On the
solution for the unrounded $B$ its probability of reporting the true
word is at least
\[
        \tfrac13(\rho^{2n}/256-\eps)
        \ \ge\ \rho^{2n}/768-\eps/3 ,
\]
where the error accounts for rounding $A'$. Round $B$ using
\eqref{eq:rounding} with the target $\kappa$ and $s$. The spectrum
before this rounding lies in $[2/\kappa,7/8]$, and the probability
changes by at most another $\eps$. For the returned state in
\eqref{eq:weak} the probability is at least
$\tfrac12(\rho^{2n}/768-3\eps)\ge(2^{-27})^n$.
Each query still uses $O(1)$ bit queries. The matrix entries before rounding are algebraic functions of
finite binary data. Their rounded values can therefore be determined
by exact comparisons with dyadic midpoints, with a fixed rule for ties. Applying
Lemma~\ref{lem:biased} gives $\Omega(n\kappa')$ queries, which is
the required bound in this range.
\end{proof}

\section{An optimal algorithm for three-sparse systems}
\label{sec:threeupper}

\begin{theorem}\label{thm:threeupper}
Let $A$ be Hermitian, with $\kappa^{-1}I\preceq A\preceq I$ and
at most three nonzero entries per row, including the diagonal. For
$\kappa\ge 2$ and $0<\eps<1/10$, there is a heralded algorithm with
success probability at least $2/3$ and conditional trace distance at
most $\eps$ from $X_A$. It uses
\[
 O\bigl(\kappa+\sqrt{\kappa}\log(1/\eps)\bigr)
\]
matrix queries. The algorithm requires no prior ordering of the vertices.
\end{theorem}

Every diagonal entry is positive, so the graph of nonzero off-diagonal
entries consists of paths, cycles and isolated vertices. A ball of radius $r\ge1$ contains at most $2r+1$ vertices.
We use this bound twice. Overlapping balls give block encodings of a
sequence of matrix polynomials with a bounded product of relative
normalization factors. Nested amplitude amplification then prepares
an approximate solution in $O(\kappa)$ queries. A separate block
encoding of the final residual improves the accuracy to $\eps$.

\subsection{Local block encodings}

A block encoding of $V$ with normalization $\alpha$ is a unitary $U$
such that $(\bra{0}\otimes I)U(\ket{0}\otimes I)=V/\alpha$,
where $\ket0$ denotes all ancillas in their zero state. Each finite
register of oracle answers has finitely many possible values. For
each value we may prescribe a unitary, including an exact dilation
of a contraction. The direct sum of these unitaries, controlled by the
answer register, is independent of the input oracle. On inadmissible
records it can be defined as the identity. This implementation makes
no assumption about the gate cost of the controlled unitary.

Write $B_r(x)$ for the ball in the off-diagonal graph. Its size is at
most $2r+1$. Each vertex can be examined with a constant number of location
and value queries, including the tests for zero padding. A reversible
exploration in superposition, padded to its worst-case length, can therefore
record the vertices and their incident entries in $O(r)$ queries for $r\ge1$.
If $V=p(A)$ for a real polynomial $p$ of degree at most $r$, then $V_{xy}=0$
at distance greater than $r$, and the record at $x$ determines row $x$ of
$V$. Indeed, every walk of length at most $r$ starting at $x$ stays inside
this ball.

\begin{lemma}\label{lem:ballencoding}
Let $r\ge1$ be an integer and let $p$ be a known real polynomial
of degree at most $r$. Suppose $b>0$ is a known bound on
$\norm{V}$ for $V=p(A)$. For $0<\omega\le1$, the following exact
block encodings of $V$ are available.
\begin{enumerate}
\item With normalization $(2r+1)b$, the query cost is $O(r)$.
\item With normalization $(1+\omega)b$, the query cost is
$O(r^{3/2}/\omega)$.
\end{enumerate}
\end{lemma}

\begin{proof}
For the first assertion put $d=2r+1$. For a row $x$, prepare a uniform
superposition over $d$ slots. Each $y\in B_r(x)$ occupies one slot, with
label $(x,y)$ and an auxiliary qubit whose amplitude on $\ket0$
is $\overline{V_{xy}}/b$.
For a column $y$ prepare the corresponding uniform superposition with
labels $(x,y)$ for $x\in B_r(y)$ and auxiliary bit zero. Give unused
slots disjoint row and column labels. The lists can be sorted locally
and the slot indices erased using the labels. Uncompute each exploration
using its original vertex. The two isometries have overlap matrix
$V/(db)$, giving the desired block by composing one unitary extension
with the inverse of the other.

For the second assertion take
\[
 R=\left\lceil 10r\sqrt{2r+1}/\omega\right\rceil,\qquad
 n_x=|B_R(x)|,\qquad
 J\ket{x}=\frac{1}{\sqrt{n_x}}\sum_{z\in B_R(x)}\ket{z,x}.
\]
For each $z$ define a matrix $V_z$ on $B_R(z)$ by
\[
 (V_z)_{xy}=V_{xy}\frac{\sqrt{n_x n_y}}{|B_R(x)\cap B_R(y)|}.
\]
The denominator is positive since the intersection contains $z$.
Counting the centers shared by $x$ and $y$ gives the exact identity
\[
 J^\dagger\left(\bigoplus_z V_z\right)J=V.
\]
Moving a center one edge in a path or cycle loses at most two vertices
of its ball. At distance at most $r$, the intersection thus has size
at least $\max(n_x,n_y)-2r$. If either size is below $R$, the whole
component has fewer than $R$ vertices and both balls coincide.
Otherwise, since $R\ge4r$, the multiplier of every nonzero entry lies in
$[1,1+4r/R]$. Relative to the principal submatrix of $V$ the perturbation
has absolute row sums at most
\[
 (4r/R)\sqrt{2r+1}\,b\le\omega b,
\]
by the row Euclidean norm bound. Hermiticity gives
$\norm{V_z}\le(1+\omega)b$. The ball of radius $2R+r$ at $z$ determines
the entire matrix $V_z$, including all intersection counts.
A unitary extension of $J$ can be implemented by computing $B_R(x)$,
preparing the uniform superposition over its vertices and erasing the
record using $x$. We then apply a dilation of $V_z/((1+\omega)b)$
controlled by $z$. The register containing $z$ is unchanged, so we
can erase the information computed for the dilation even if the
second register has changed. Applying the inverse of the extension
of $J$ completes the encoding. The query cost is $O(R)$.
\end{proof}

\subsection{A sequence of polynomial inverses}

To prove Theorem~\ref{thm:threeupper}, set $q=3^8$ and $K_i=q^i$.
Let $L$ be the least
positive even integer with $K_L\ge\kappa$. Thus $K_L<q^2\kappa$. Put
\[
 H_i=A+(I-A)/K_i\quad(0\le i<L),\qquad H_L=A .
\]
In particular $H_0=I$. All these matrices commute and have spectra in
$[1/K_i,1]$ at stage $i$. For $1\le i\le L$,
\[
 \norm{H_{i-1}H_i^{-1}}\le q+\mathbf 1_{\{i=L\}}.
\]
For $i<L$ this follows from $H_{i-1}\preceq qH_i$. For the last step
use $I\preceq K_L A$.

Let $\delta_0=0$ and $\delta_i=q^{-2i-1}$ for $i\ge1$.
With $T_r$ the Chebyshev polynomial of the first kind, take
\[
 r_i=\left\lceil(2i+2)\sqrt{K_i}\log q\right\rceil,\qquad
 f_i(x)=
 \frac{T_{r_i}((1+K_i^{-1}-2x)/(1-K_i^{-1}))}
 {T_{r_i}((1+K_i^{-1})/(1-K_i^{-1}))}.
\]
Since $f_i(0)=1$, the quotient $(1-f_i(x))/x$ is a polynomial.
Write $Q_i$ for its evaluation at $H_i$. On $[1/K_i,1]$ the numerator
has modulus at most one. The denominator is
$\cosh(r_i\log((\sqrt{K_i}+1)/(\sqrt{K_i}-1)))$, hence
\[
 \norm{I-H_iQ_i}\le 2\exp(-2r_i/\sqrt{K_i})\le \delta_i/2 .
\]

Starting from $P_0=I$ and $E_0=0$, define
\[
 V_i=H_{i-1}Q_i(I+E_{i-1}),\qquad
 P_i=P_{i-1}V_i,\qquad E_i=I-H_iP_i.
\]
The factor $I+E_{i-1}$ ensures that the preceding residual enters
quadratically. Commutativity gives
\[
 E_i=I-H_iQ_i+H_iQ_i E_{i-1}^2.
\]
Since $\delta_{i-1}^2\le\delta_i/q$ for $i\ge2$, induction yields
$\norm{E_i}\le\delta_i$. Let $D_i$ be the maximum of the degrees of the polynomials
defining $P_i,E_i,V_i$ in $A$, before any evaluation at $A$.
The recurrences give
\[
 D_i\le 2D_{i-1}+r_i+1\le 10(i+1)\sqrt{K_i}\log q
 \qquad(D_0=0),
\]
where the second inequality follows by induction using $\sqrt q=81$.

Apply the second part of Lemma~\ref{lem:ballencoding} to $V_i$ with
$\omega_i=2^{-i}$ and
\[
 b_i=(q+\mathbf 1_{\{i=L\}})(1+\delta_i)(1+\delta_{i-1}),
 \qquad \alpha_i=(1+\omega_i)b_i .
\]
Indeed $\norm{V_i}\le b_i$ by inserting $H_i^{-1}H_i$ before $Q_i$.
The normalization product $\Lambda_i=\prod_{k=1}^i\alpha_k$ and the
query cost $c_i$ of this block encoding satisfy
\begin{equation}\label{eq:threescales}
 K_i\le\Lambda_i\le C K_i,\qquad
 c_i=O\bigl(i^{3/2}2^i3^{6i}\bigr)
\end{equation}
for an absolute $C$. The product bound follows from summability of
$\delta_i$ and $\omega_i$ and the single exceptional last factor.
For the unit right-hand side $\ket{b}$ put $z_i=\norm{P_i\ket{b}}$.
Since $P_i=H_i^{-1}(I-E_i)$ and $H_i\succeq A$, simultaneous
diagonalization gives
\begin{equation}\label{eq:threeznorm}
 z_0=1,\qquad z_i\le 2z_L,\qquad 1/2\le z_L\le 2\kappa .
\end{equation}

\subsection{Nested amplitude amplification}

The norm $z_L$ of the unnormalized approximation is unknown.
We run a sequence of trials indexed by $j=0,\ldots,8L$, with trial
$j$ corresponding to the scale $3^j$ for $z_L$. Each trial starts
with a fresh preparation of $\ket b$. We stop at the first successful
trial and apply the residual correction only to its output.

For a fixed trial $j$ and $0\le i\le L$, define
\[
 m_i=8i-\min(i,L-i),\qquad h_i=\max(0,m_i-j),
 \qquad a_i=3^{h_i-h_{i-1}}\quad(i\ge1).
\]
The integers $a_i$ are odd. The increments of $m_i$ equal $7$ for
$i\le L/2$ and $9$ thereafter. This choice bounds both the loss in
success amplitude and the cost of repeated applications of the
earlier circuits.

Initialize an independent flag with success amplitude $\xi=1/100$.
At stage $i$, append the block encoding of $V_i$ to the circuit for
stage $i-1$. Retain all earlier flags and work registers. The success
projector is the tensor product of the preceding success projector
and the projector onto the zero ancillas of the new block encoding.
Apply $(a_i-1)/2$ iterations of amplitude amplification to this
extended circuit~\cite{amp}. The reflection about the initial state
uses the preparation of $\ket b$ and its inverse. Only the final
success test of a trial is measured.

Since $V_iP_{i-1}=P_i$, the projection onto the success subspace
at stage $i$ has system vector proportional to $P_i\ket b$.
Relative to the unit vector $P_i\ket b/z_i$, its signed amplitude
$u_i$ obeys the exact rotation formula
\[
 u_0=\xi,\qquad v_i=u_{i-1}\frac{z_i}{\alpha_i z_{i-1}},
 \qquad u_i=\sin(a_i\arcsin v_i).
\]
Here $v_i$ is the amplitude before amplification.
Every successful trial thus prepares the same state up to a global
phase, regardless of the sign of $u_L$.
The inequality $|\sin(a\theta)|\le a|\sin\theta|$ for positive
integers $a$ gives
\[
 |u_i|\le d_i:=\xi\,3^{h_i}z_i/\Lambda_i,\qquad
 a_i|v_i|\le d_i .
\]
Since $3^{8L}=K_L$, the bounds in \eqref{eq:threeznorm} imply that
some trial satisfies $1/3\le z_L/3^j\le2$. Fix such a trial.
Whenever $a_i>1$, we have
$h_i=m_i-j$, so
\[
 d_i\le 4\xi\,3^{-\min(i,L-i)} .
\]
For $v_i\ge0$ this implies $a_i\arcsin v_i\le\pi d_i/2<\pi/2$.
Since $\arcsin v_i\ge v_i$, monotonicity of sine and
$a_i v_i\le d_i$ give
\[
 u_i=\sin(a_i\arcsin v_i)\ge\sin(a_i v_i)
       \ge a_i v_i(1-d_i^2/6).
\]
If $a_i=1$ then $u_i=v_i$. Starting with $u_0=\xi>0$, induction
gives nonnegative amplitudes throughout this trial. Multiplying
the lower bounds and cancelling the intermediate $z_i$ yields
\[
 u_L\ge d_L\prod_{i:\,a_i>1}(1-d_i^2/6)\ge d_L/2
 \ge \xi/(6C).
\]
Here $\sum_{i:\,a_i>1}d_i^2\le 32\xi^2\sum_{k\ge0}9^{-k}<1$.
Thus the probability that at least one trial succeeds is bounded
below by an absolute constant.

Each amplification at stage $i$ uses $a_i$ copies of the newly extended
circuit or its inverse, counting the initial copy. The cost from block
$i$ in trial $j$ is at most $c_i3^{h_L-h_{i-1}}$.
For $j\le m_{i-1}$ the multiplier is $K_L3^{-m_{i-1}}$.
For larger $j$ the multipliers form a decreasing geometric sequence.
Thus
\[
 \sum_{j=0}^{8L}3^{8L-j-\max(0,m_{i-1}-j)}
 \le (m_{i-1}+2)K_L3^{-m_{i-1}}.
\]
Since $m_{i-1}\ge7(i-1)$, \eqref{eq:threescales} bounds the total cost by
\[
 O\left(K_L\sum_{i\ge1}i^{5/2}(2/3)^i\right)=O(\kappa).
\]

\subsection{Correcting the final residual}

For the residual we use the first part of Lemma~\ref{lem:ballencoding}.
It gives a block encoding
of $E_L$ with normalization $\gamma=(2D_L+1)\delta_L\le1/K_L$
and cost $O(L\sqrt{K_L})$. The inequality follows from the degree
bound, since $20(L+1)\log q+1\le q\sqrt{K_L}$ for $L\ge2$.
Set
\[
 M=\left\lceil\frac{\log(4/\eps)}{\log K_L}\right\rceil,
 \qquad W=\sum_{k=0}^{M-1}E_L^k .
\]
Implement a linear combination of powers \cite{lcu} by preparing the
index $k$ with amplitudes proportional to $\gamma^{k/2}$, applying
$k$ block encodings with fresh ancillas in that branch, and undoing
the index preparation. This needs at most $M-1$ controlled calls to
the block encoding and has normalization
$\sum_{k=0}^{M-1}\gamma^k\le 2$. The smallest singular value of $W$
is at least $1-\delta_L/(1-\delta_L)>1/2$, so postselection on its
block succeeds with constant probability. The resulting vector is
proportional to
\[
 WP_L\ket b=(I-E_L^M)A^{-1}\ket b .
\]
Its relative vector error before normalization is at most
$\delta_L^M\le\eps/4$. Normalizing increases this bound by at most
a factor of two, which also bounds the pure-state trace distance.
An attempt fails if all trials fail or if the single residual
correction fails. Repeating the entire procedure a fixed number of
times raises the success probability to at least $2/3$. Since
$\log K_L=L\log q$ and $K_L=\Theta(\kappa)$, the query cost of the
correction in each attempt is
\[
 O(ML\sqrt{K_L})=
 O\bigl(\sqrt{\kappa}\log\kappa+\sqrt{\kappa}\log(1/\eps)\bigr)
 =O\bigl(\kappa+\sqrt{\kappa}\log(1/\eps)\bigr).
\]
Adding the preparation cost proves Theorem~\ref{thm:threeupper}.
\hfill$\square$

\section{Proof of the main theorem and the case of a basis vector}
\label{sec:completion}

\begin{proof}[Proof of Theorem~\ref{thm:classification}]
Proposition~\ref{prop:constant} gives the first lower bound and covers
$\eps>\eps_0$ throughout. Proposition~\ref{prop:path} gives the second
lower bound. Propositions~\ref{prop:many} and~\ref{prop:four} give the
third. All have been proved for the weaker output condition
\eqref{eq:weak}.

The marked construction uses $Ju=O(\kappa^2s)$ coordinates. In
the other constructions the number of frequency blocks is
$k^n\le(1/\eps)^{(\log k)/(4\log 200)}$. The path uses
$O(\sqrt\kappa(n+1))$ coordinates per block, and
Lemma~\ref{lem:transfer} bounds the size of each layered graph by a
polynomial in $s,\kappa,1/\eps$. Lemma~\ref{lem:four} changes dimension
by only a constant factor. In each case we can add an identity summand
and pad the right-hand side with zeros to reach any larger dimension.
All right-hand sides are uniform over specified subsets of coordinates.
The graph and permutations in Lemma~\ref{lem:transfer} depend on the
parameters alone. They can therefore be fixed in the circuit that
simulates matrix queries. Their construction need not be efficient
for this query lower bound.

For the upper bounds, the general solver of
Bravo-Prieto, Harrow and Kothari~\cite[Theorem~4]{bhk} applies for
$s\ge4$, and Theorem~\ref{thm:threeupper} applies for $s=3$.
To pad to a power of two, use $A\oplus I$ and $(b,0)$. Extend each
old location permutation by the identity and list the diagonal first
in new rows and columns. A padded query uses at most one controlled
query. Measuring which summand contains the output and replacing
the second outcome by $\ket b$ fixes the target and cannot increase
trace distance.

For $s\le2$ every component of the off-diagonal graph has at most two
vertices. We can read the entire component of a vertex in $O(1)$
queries. There is an exact block encoding of $A^{-1}/\kappa$ at the
same cost. Compute the component label, say the least vertex, and the
local coordinate of the vertex. With this label compute the component
matrix and apply a unitary dilation of its inverse divided by
$\kappa$. Uncompute the matrix using the label, and convert the local
coordinate back to a vertex. The success amplitude on $\ket b$ is
$\norm{A^{-1}\ket b}/\kappa\ge1/\kappa$. Amplitude amplification
with an unknown success probability~\cite{amp} gives a constant success
probability in $O(\kappa)$ worst-case queries. For example, if
$\theta$ is the success angle, use the original preparation half the
time and otherwise a uniform number of Grover iterations from $0$ to
$M-1$, $M=\lceil 4\kappa\rceil$. For $\theta\ge\pi/4$ the first choice
suffices. For $\theta<\pi/4$ the second has mean success
$1/2-\sin(4M\theta)/(4M\sin(2\theta))\ge1/4$.
A constant number of repetitions gives the required probability,
and the conditional solution is exact. All upper bounds therefore
give heralded algorithms and also meet \eqref{eq:weak}.
\end{proof}

\subsection{A prescribed basis vector}

The $\Omega(\kappa)$ lower bound in Proposition~\ref{prop:constant}
uses a superposition over many components. If the source is a
single vertex, the support of a polynomial approximation is confined
to a ball about that vertex.

\begin{corollary}\label{cor:basis}
For $s=3$ and a prescribed basis vector $\ket b=\ket{x}$,
the worst-case heralded query complexity is
$\Theta(\sqrt{\kappa}\log(1/\eps))$ for sufficiently large dimension.
The lower bound already holds for the family of real symmetric
tridiagonal systems with the source at an endpoint.
\end{corollary}
\begin{proof}
For the upper bound use the polynomial of
Section~\ref{sec:threeupper} with $K_i$ replaced by $\kappa$ and
$r=\lceil\sqrt{\kappa}\log(4/\eps)\rceil$. The polynomial
$Q(t)=(1-f(t))/t$ in a scalar variable has
$\norm{I-AQ(A)}\le\eps/2$. Hence $Q(A)\ket b$ has relative vector
error at most $\eps/2$. The ball of radius $r$ about the given vertex
determines this whole vector by the walk expansion. Read the ball in
$O(r)$ queries and prepare the normalized vector from the resulting
record.

For the lower bound take the given source at vertex zero, using a
public permutation of the vertex labels if necessary. For
$\kappa\ge16$ use the same $H,\lambda$ and shift matrix as in
Proposition~\ref{prop:path}, now on one path. Put $H-1$ known positive
edges first, then $l$ edges with independent unknown signs, then
$H-1$ known positive edges. Choose
\[
 l=\max\{1,\lfloor H\log(1/\eps)/8\rfloor\}.
\]
The solution at vertex $j$ is proportional to $\lambda^j$ times the
product of the preceding signs. Let $u,w$ be the positive unit vectors
proportional to $\lambda^j$ on the first and last $H$ vertices,
respectively, extended by zero. Their supports are disjoint.
The expectation of $uw^\top+wu^\top$ multiplied by the parity of
the unknown signs is at least
\[
       2(1-\lambda^{2H})\lambda^{H-1+l}
       \ \ge\ 2(1-e^{-2}) e^{-1}
                 \min\{1/2,\eps^{1/4}\}>2\eps .
\]
Indeed $(H-1)\log(1-1/H)\ge-1$, and for $l>1$ we use
$\log\lambda\ge-2/H$. The last strict inequality holds for
$0<\eps<1/10$. For $2\le\kappa<16$ use $l=\max(1,\lfloor
\log(1/\eps)/(2\log8)\rfloor)$ unknown signs in the shorter
construction $3(I-J_g/8)/4$ of Proposition~\ref{prop:path}, with
no frequency label. The observable between the two endpoints has
signed expectation at least $2(3/4)^2 8^{-l}$. If $l=1$, the exact
signed expectation is $16/65>2\eps$. If $l>1$, the stated lower
bound exceeds $2\eps$ because $8^{-l}\ge\sqrt{\eps}$.

In either case measure the two effects $(I\pm O)/2$ for the indicated
observable $O$, guessing a fair sign on flagged failure. The resulting
expected sign has strictly positive correlation with parity at every
input. Each matrix query can be simulated by constantly many sign
queries. After $T$ sign queries the expected sign is a multilinear
polynomial of degree at most $2T$ in the unknown signs. This follows
by induction on amplitudes, then squaring and reducing each squared
sign to one~\cite{poly}. A polynomial of degree less than $l$ is
orthogonal to their product under uniform signs. Thus $\Omega(l)$
queries are necessary, which proves the claim.
\end{proof}

\begin{remark}\label{rem:basisweak}
For the tridiagonal family in Corollary~\ref{cor:basis}, the
distinction between the two output requirements is essential.
Take $\kappa=2$, a known tridiagonal ordering, and the first vertex as
source. Requirement~\eqref{eq:weak} can then be met with zero queries
even at zero error. To see this, write $\psi=x_A$ and
$q=3-2\sqrt2$. For each $j\ge1$ the inverse polynomial of degree
$j-1$ used above gives zero at vertex $j$ when applied to the source.
The corresponding degree-$j$ Chebyshev residual has norm at most
$2q^j$. Hence $|\psi_j|\le 2q^j$ after normalization. Put $w_0=1$,
$w_j=2q^j$ for $1\le j<D$, and $W=\sum_j w_j\le\sqrt2$.
The fixed density matrix $\tau=\diag(w_j)/W$ satisfies
\[
 \bra{\psi}\tau^{-1}\ket{\psi}
 =W\sum_j|\psi_j|^2/w_j\le W^2\le2.
\]
Conjugating by $\tau^{-1/2}$ shows that this is equivalent to
$\tau\succeq X_A/2$. Thus $\tau=X_A/2+(2\tau-X_A)/2$ is a valid
output for every such $A$. The right-hand side in Proposition~\ref{prop:path} is a
superposition over frequency blocks, so this example does not apply
to that reduction.
\end{remark}

\section{Discussion}

For three-sparse positive-definite systems the cost of increasing
the precision is additive even when the order of vertices along each
path or cycle is unknown. Allowing three off-diagonal entries per row
changes the coefficient of $\log(1/\eps)$ from order $\sqrt{\kappa}$
to order $\kappa$. For example, at $\eps=\exp(-\kappa)$ the two costs
at sparsities three and four are respectively $\Theta(\kappa^{3/2})$
and $\Theta(\kappa^2)$.

The proof leaves two construction problems open. Can the graph
and permutations in Lemma~\ref{lem:transfer} be
constructed explicitly with a smaller dimension bound? Can the local
dilations of Lemma~\ref{lem:ballencoding} be implemented with gate
complexity close to the query complexity? The lower bound permits
both signs of off-diagonal entries. Additional restrictions on those
signs may also change the threshold.

\smallskip
\noindent\textbf{Acknowledgments.} ChatGPT assisted with the mathematical constructions, proofs, and manuscript preparation.

\end{document}